\documentclass[10pt,letterpaper,journal]{IEEEtran}
\usepackage[letterpaper,margin=1in]{geometry}
\usepackage{amsmath,amssymb,amsfonts,amsthm}
\usepackage{booktabs,array,tabularx,multirow}
\usepackage[ruled,linesnumbered,lined,longend]{algorithm2e}
\SetKwInput{KwIn}{Input}
\SetKwInput{KwOut}{Output}
\SetKwFor{For}{for}{do}{end}
\SetKwFor{ForEach}{for each}{do}{end}
\SetKwIF{If}{ElseIf}{Else}{if}{then}{else if}{else}{end}
\SetKw{Return}{return}
\DontPrintSemicolon
\SetAlgoNlRelativeSize{-1}
\SetNlSty{textbf}{}{}
\SetAlCapFnt{\small\bfseries}
\SetAlCapNameFnt{\small\normalfont}
\SetAlgoCaptionSeparator{ }
\SetAlgoSkip{medskip}
\usepackage{xcolor}
\usepackage{colortbl}
\definecolor{coastrowgray}{gray}{0.92}
\usepackage{cite,url,graphicx}
\usepackage[colorlinks=true,citecolor=blue,linkcolor=blue,urlcolor=blue]{hyperref}
\providecommand{\doi}[1]{\href{https://doi.org/#1}{\nolinkurl{#1}}}
\usepackage{orcidlink}
\usepackage{tikz}
\usetikzlibrary{arrows.meta,positioning}
\hypersetup{pdftitle={COAST: Accurate and Efficient Homomorphic Softmax via Anchor Error Cancellation},pdfauthor={Rui Li, Wenyuan Wu, Weijie Miao},pdfsubject={IEEE Transactions on Information Forensics and Security},pdfkeywords={Fully homomorphic encryption, softmax, privacy-preserving inference}}
\usepackage{balance}
\usepackage{needspace}
\newtheorem{theorem}{Theorem}
\newtheorem{lemma}[theorem]{Lemma}
\newtheorem{proposition}[theorem]{Proposition}

\newcommand{\softmax}{\operatorname{Softmax}}

\newcommand{\TV}{\operatorname{TV}}

\newcommand{\CC}{\mathrm{CC}}
\newcommand{\CP}{\mathrm{CP}}
\newcommand{\Rot}{\mathrm{Rot}}

\newcommand{\norm}[1]{\left\lVert #1\right\rVert}

\newcommand{\e}[1]{\!\times\!10^{#1}}
\newcolumntype{Y}{>{\raggedright\arraybackslash}X}
\newcommand{\used}{\tikz[baseline=-0.45ex]{\fill (0,0) circle[radius=2.35pt];}}
\newcommand{\notused}{\tikz[baseline=-0.45ex]{\draw[line width=0.45pt] (0,0) circle[radius=2.125pt];}}
\begin{document}
\title{COAST: Accurate and Efficient Homomorphic Softmax via Anchor Error Cancellation}
\author{Rui~Li\,\textsuperscript{\orcidlink{0009-0009-2936-6472}},
Wenyuan~Wu\,\textsuperscript{\orcidlink{0000-0003-1169-379X}},
and Weijie~Miao\,\textsuperscript{\orcidlink{0009-0009-9205-6207}}%
\thanks{This work was supported in part by the National Key Research Project of China under Grant 2025YFA1017201, and in part by the National Natural Science Foundation of China (NSFC) under Grant 12571553. \textit{(Corresponding author: Wenyuan Wu.)}}%
\thanks{Rui Li and Wenyuan Wu are with the Chongqing Key Laboratory of Secure Computing for Biology, Chongqing Institute of Green and Intelligent Technology, Chinese Academy of Sciences, 266 Fangzheng Avenue, Beibei District, Chongqing 400714, China (e-mail: \href{mailto:lirui232@mails.ucas.ac.cn}{lirui232@mails.ucas.ac.cn}; \href{mailto:wuwenyuan@cigit.ac.cn}{wuwenyuan@cigit.ac.cn}).}%
\thanks{Weijie Miao is with the Department of Industrial and Systems Engineering, The Hong Kong Polytechnic University, Hung Hom, Hong Kong, China (e-mail: \href{mailto:weijie.miao@connect.polyu.hk}{weijie.miao@connect.polyu.hk}).}}
\markboth{IEEE TRANSACTIONS ON INFORMATION FORENSICS AND SECURITY}{COAST: Accurate and Efficient Homomorphic Softmax}
\maketitle
\begin{abstract}
Softmax is expensive under homomorphic encryption because accurate approximation of its exponential and reciprocal operations over wide dynamic ranges requires high multiplicative depth and costly bootstrapping. We propose COAST, an accurate and efficient homomorphic softmax method that reconstructs probabilities from the original logits using a low-cost, coarse log-partition anchor. Cancellation of the shared anchor error during normalization relaxes intermediate precision requirements and reduces bootstrapping overhead. We establish an output-error bound over specified approximation domains. Furthermore, for fixed polynomial degrees, COAST has $O(n)$ time complexity and $O(\log n)$ multiplicative depth for $n$ logits. Zero-shot plaintext evaluation on five benchmarks with Llama-3.1-8B, Qwen3.8-27B, and Gemma-4-31B shows that COAST largely preserves model accuracy. In 128-key encrypted experiments, compared with THOR (CCS~'25) and Cho et al.'s Algorithm~2 (CCS~'24), COAST reduces maximum absolute error by factors of up to $3.0\e{4}$ and $7.3\e{4}$ and achieves speedups of up to $2.36\times$ and $4.80\times$, respectively.
\end{abstract}

\section{Introduction}
\IEEEPARstart{H}{omomorphic} encryption enables a server to evaluate arithmetic circuits without learning their inputs. CKKS supports approximate vector arithmetic and is particularly suitable for encrypted neural inference~\cite{ckks}. Nevertheless, softmax remains a difficult operator: it combines an exponential, a reduction, and an input-dependent division.

Existing systems address this difficulty through different decompositions. NEXUS, MOAI, and Euston approximate exponentials after a public shift and then invert a row sum~\cite{nexus,moai,euston}. Cho et al. interleave normalization and squaring to control intermediate ranges~\cite{cho}. THOR and Cachemir combine polynomial exponentials with iterative normalization~\cite{thor,cachemir}; THEMIS conditions an initial denominator and concentrates precision in the final normalization~\cite{themis}. These approaches are not interchangeable: packing, input domains, iteration counts, and refresh placement determine both cost and accuracy.

A common design objective is to compute each intermediate normalization factor accurately enough that the final probabilities remain accurate. We ask a different question: \emph{can expensive approximation and refresh errors be directed into a quantity that is algebraically irrelevant to the final normalized distribution?} For softmax, a row-wise additive offset is such a quantity. Yet an arbitrary public shift does not necessarily condition the denominator. The useful target is a coarse approximation to the \emph{log partition}.

For $\Lambda(x)=\log\sum_j e^{x_j}$, let $a$ satisfy $|a-\Lambda(x)|\le\eta$. The shifted exponentials $w_i=e^{x_i-a}$ sum to $D_*=e^{\Lambda-a}\in[e^{-\eta},e^\eta]$, and $w_i/D_*$ are the exact softmax probabilities. Thus, the anchor need only be accurate to a moderate constant, while the final denominator has a condition number bounded by $e^{2\eta}$. Its interval is independent of the original logit offset and, for fixed $\eta$, of the row length. The challenge is to compute this anchor cheaply, preserve a common offset across the row, and reconstruct accurate probabilities without feeding tree errors into their relative shape.

COAST addresses these challenges by separating coarse numerical conditioning from accurate probability reconstruction. A low-degree reduction tree supplies a shared log-partition anchor; a compact-domain reconstruction tail then recovers probabilities from the original logits. This precision separation places costly intermediate approximation and refresh errors in a shared offset that normalization cancels.

Our contributions are threefold.
\begin{enumerate}
\item \textbf{Error-cancelling homomorphic softmax.} We propose COAST, which combines a low-cost polynomial tree for a coarse log-partition anchor with accurate probability reconstruction from retained logits. The shared anchor conditions each row's denominator while directing intermediate approximation and refresh errors into a common offset. This design relaxes intermediate precision requirements and reduces costly bootstrapping without changing the target softmax function.
\item \textbf{Complexity analysis and error bounds.} We establish $O(n)$ time complexity and $O(\log n)$ multiplicative depth for fixed polynomial degrees, together with packing-aware multiplication and bootstrap counts. Over the specified approximation domains, the reconstruction satisfies $E_\infty\le\rho/(1-\rho)+2r$, where $\rho=\ell\tau e^\eta<1$ aggregates carrier error and $r$ controls the reciprocal residual. The bound provides a quantitative rule for selecting intermediate precision and tail degrees while preserving nonnegative, unit-sum outputs in real arithmetic.
\item \textbf{Accuracy and efficiency across models and tasks.} We evaluate COAST on Llama-3.1-8B, Qwen3.8-27B, and Gemma-4-31B across five benchmarks using zero-shot evaluation. Accuracy changes remain within $-0.44$ to $+0.22$ percentage points across all 15 model--task pairs. These results demonstrate robust task-level accuracy across the evaluated models and benchmarks. In the 128-key encrypted experiments, COAST meets the numerical target using one or two bootstraps. It reduces maximum absolute error by factors of up to $3.0\e{4}$ and $7.3\e{4}$ relative to THOR and Cho et al.'s Algorithm~2, with speedups of up to $2.36\times$ and $4.80\times$, respectively.
\end{enumerate}

\section{Preliminaries and Related Work}
\subsection{Problem and Threat Model}
Let $x\in\mathbb R^n$ be a row of logits with a public validity mask $m\in\{0,1\}^n$. The row width is $n$, including padding, and its valid length is $\ell=\sum_i m_i\ge1$. We target
\begin{equation}
 p_i=\frac{m_i e^{x_i}}{\sum_{j:m_j=1}e^{x_j}},\qquad
 \Lambda=\log\sum_{j:m_j=1}e^{x_j}.
 \label{eq:target}
\end{equation}
The server receives encrypted logits and returns encrypted probabilities. The client retains the secret key and alone observes decrypted outputs; neither decrypted values nor decryption-status feedback is returned to the server. The server is honest-but-curious; dimensions, masks, the compiled plan, and evaluation keys are public.

Input confidentiality follows from the underlying CKKS instantiation and its evaluation-key assumptions~\cite{ckks}. We analyze numerical correctness over the approximation domains defined in Section~\ref{sec:method}.

\subsection{Notation}
Table~\ref{tab:notation} summarizes the notation used throughout the paper. Cost counts refer to operations outside the bootstrap circuit. Algebraic multiplicative depth measures the longest chain of ciphertext products; consumed CKKS levels additionally reflect rescaling and public products. Error metrics include masked positions. We use $E_1$ as a half-$L_1$ error, and as total variation when both vectors are probability distributions. Plaintext results evaluate the fixed polynomial circuit in floating point; HE execution error compares its encrypted and plaintext outputs.

\begin{table}[t]
\caption{Main notation.}
\label{tab:notation}
\centering\footnotesize
\renewcommand{\arraystretch}{1.10}
\setlength{\tabcolsep}{4pt}
\begin{tabularx}{\columnwidth}{@{}>{\raggedright\arraybackslash}p{1.65cm}Y@{}}
\toprule
Symbol & Meaning \\
\midrule
$x$, $p$ & Input logit row and its exact softmax. \\
$n$, $\ell$, $m$ & Row width, valid length, and public mask; $\ell=\sum_i m_i$. \\
$[z]$ & CKKS ciphertext encoding $z$. \\
$N$, $S$ & Ring dimension and slot count, $S=N/2$. \\
$\Lambda$, $a$ & Exact log partition and coarse anchor. \\
$\eta$ & Anchor-error budget, $\lvert a-\Lambda\rvert\le\eta$. \\
$h$, $\Pi$ & Tree height $\lceil\log_2n\rceil$ and fixed execution plan. \\
$R_v$, $Q_v$ & Input span and polynomial of tree node $v$. \\
$W$ & Bound on $\Lambda-\min_{i:m_i=1}x_i$. \\
$P$, $\tau$ & Half-exponential approximant and carrier bound $\lvert P(t)^2-e^t\rvert\le\tau$. \\
$v_i$, $D$ & Positive carrier and row sum, $D=\sum_i v_i$. \\
$[A,B]$ & Approximation interval for the denominator. \\
$b(D)$, $r$ & One-sided reciprocal and its error parameter. \\
$\rho$ & Aggregate carrier error, $\rho=\ell\tau e^\eta<1$. \\
$u_i$ & Uniform masked probability, $u_i=m_i/\ell$. \\
$\mu(d)$, $\delta(d)$ & Product count and depth of the selected degree-$d$ evaluator. \\
$M_\CC$, $M_\CP$ & Ciphertext--ciphertext products (including squares) and rescaled plaintext--ciphertext products. \\
$M_\Rot$, $B_{\rm BTS}$ & Rotations and ciphertext bootstrap invocations. \\
$L_{\rm in/out}$ & Available input/output CKKS levels. \\
$E_\infty$, $E_1$ & $\norm{y-p}_\infty$ and $\tfrac12\norm{y-p}_1$ for a computed output $y$. \\
\bottomrule
\end{tabularx}
\end{table}

\begin{table*}[t]
\caption{Comparison of homomorphic softmax approaches.}
\label{tab:related}
\centering\footnotesize
\renewcommand{\arraystretch}{1.26}
\setlength{\tabcolsep}{4pt}
\begin{tabular*}{\textwidth}{@{\extracolsep{\fill}}lcccll@{}}
\toprule
\multirow{2}{*}{Method} & \multicolumn{3}{c}{Cryptographic tools} & \multicolumn{2}{c}{Softmax design} \\
\cmidrule(lr){2-4}\cmidrule(l){5-6}
 & CKKS & TFHE & Func.\ BTS & Conditioning / approximation & Normalization / evaluation \\
\midrule
NEXUS~\cite{nexus} & \used & \notused & \notused & Public shift; repeated squaring & Goldschmidt reciprocal \\
MOAI~\cite{moai} & \used & \notused & \notused & Public shift; rotation-free packing & Goldschmidt reciprocal \\
Euston~\cite{euston} & \used & \notused & \notused & Scaled polynomial exponential & Goldschmidt reciprocal \\
Cho Alg.~2~\cite{cho} & \used & \notused & \notused & Normalize-and-square & Repeated inverse square roots \\
Cho Alg.~4~\cite{cho} & \used & \notused & \notused & Normalize-and-square & Accumulated normalization factor \\
THOR~\cite{thor} & \used & \notused & \notused & Square-and-normalize & Goldschmidt + aSOR \\
Cachemir~\cite{cachemir} & \used & \notused & \notused & Profiled ranges; square-and-normalize & Goldschmidt reciprocal \\
Tricycle~\cite{tricycle} & \used & \notused & \notused & Statistical maximum estimate & Polynomial reciprocal \\
THEMIS~\cite{themis} & \used & \notused & \notused & Row-dependent offset & Mean normalization; final reciprocal \\
\midrule
CGF-Softmax~\cite{cgfsoftmax} & \used & \notused & \notused & Mean / variance estimate & Statistical log-normalizer \\
ROSETTA~\cite{rosetta} & \used & \used & \notused & CKKS exponential & TFHE reciprocal lookup \\
Xiao et al.~\cite{functionalboot} & \used & \notused & \used & Trigonometric minimax & CKKS functional bootstrap \\
\midrule
\textbf{COAST (ours)} & \used & \notused & \notused & \textbf{Coarse log-partition anchor} & \textbf{One compact-domain reciprocal} \\
\bottomrule
\end{tabular*}\par
\vspace{7pt}
\noindent\begin{minipage}{\textwidth}\footnotesize
\used/\notused: used/not used. Func.\ BTS: CKKS functional bootstrapping. TFHE lookup includes programmable bootstrapping. aSOR: adaptive successive over-relaxation. CGF-Softmax, ROSETTA, and Xiao et al. are discussed as related work only.
\end{minipage}
\end{table*}

\subsection{Position Among Existing Approaches}
Table~\ref{tab:related} compares the cryptographic tools and softmax designs of representative methods.
NEXUS uses repeated-squaring exponentials and a Goldschmidt inverse; MOAI emphasizes rotation-free diagonal and column packing; Euston combines polynomial exponentials, squaring, and depth regulation~\cite{nexus,moai,euston}. Packing improvements alone do not resolve denominator conditioning.

Cho et al. interleave normalization and squaring with a narrow auxiliary path; Alg.~4 accumulates normalization factors~\cite{cho}. THOR uses adaptive iterative evaluation, while Cachemir targets autoregressive inference with KV-cache reuse~\cite{thor,cachemir}. Our comparison evaluates their softmax components on a common arithmetic backend.

Tricycle estimates row maxima statistically~\cite{tricycle}; its shift is input-dependent, not a fixed global offset. THEMIS conditions the initial denominator and concentrates precision in the final normalization~\cite{themis}. The evaluation specifies the additional main-thread refresh schedules used by our THEMIS implementation. COAST instead approximates the log partition coarsely and reconstructs probabilities from retained inputs.

Shifted softmax~\cite{higham} and approximate-maximum methods such as HETAL~\cite{hetal} control the exponential range. COAST uses a coarse log-partition estimate to control the denominator as well: maximum subtraction gives $[1,\ell]$, whereas a bounded log-partition error gives $[e^{-\eta},e^\eta]$. This row-wise conditioning enables a compact reconstruction interval independent of row length for fixed $\eta$.

\subsection{Model-Adapted Statistical Normalization}
\label{sec:adapted-normalization}
CGF-Softmax~\cite{cgfsoftmax} estimates the logarithmic normalizer from the row mean and variance through a second-order cumulant approximation, removing explicit maximum subtraction and division. Its model-quality evaluation includes post-replacement fine-tuning or supervised training. COAST instead retains final normalization, bounds operator error over specified domains, and evaluates model performance in a zero-shot setting.

\subsection{Hybrid Schemes and Functional Bootstrapping}
\label{sec:alternative-backends}
ROSETTA~\cite{rosetta} combines CKKS arithmetic with TFHE segmented lookup tables and scheme-aware placement. Its softmax can retain batched exponentials in CKKS while evaluating the scalar reciprocal in TFHE, accounting for scheme conversion. This remains homomorphic inference, but uses different primitives from our single-scheme arithmetic backend.

Xiao et al.~\cite{functionalboot} fuse nonlinear evaluation into CKKS functional bootstrapping through trigonometric minimax approximation and integrate linear operations into slot-to-coefficient conversion. Their approach embeds useful computation within bootstrapping itself. Together with ROSETTA, it offers an alternative execution architecture to the conventional CKKS arithmetic and refresh backend used in our experiments.

\section{Why a Fixed Shift Can Fail}
\label{sec:failure}
The identity $\softmax(x-c\mathbf1)=\softmax(x)$ holds for every real $c$~\cite{higham}. In homomorphic evaluation, the choice of shift determines the exponential domain and the denominator presented to the reciprocal circuit. This section analyzes the resulting conditioning, approximation, and convergence requirements.

\subsection{A Public Shift Cannot Reduce Cross-Row Conditioning}
For row $\nu$, define $Z_\nu=\sum_i e^{x_{\nu,i}}$ and $D_\nu(c)=e^{-c}Z_\nu$. For any two rows, $D_\nu(c)/D_{\nu\prime}(c)=e^{\Lambda_\nu-\Lambda_{\nu\prime}}$. A shared shift changes the scale but not the ratio between the largest and smallest denominators. Even rows of identical shape can cause difficulty: replacing $x$ by $x-t\mathbf1$ leaves its target probabilities unchanged but multiplies its shifted denominator by $e^{-t}$. A layer-wide maximum may keep all exponents nonpositive while placing many rows far below the inverse's useful range. Short causal rows add a further source of denominator variation.

If the denominator interval is $[D_{\min},D_{\max}]$, a scalar preconditioner cannot change $\kappa_D=D_{\max}/D_{\min}$. The best symmetric scaling for an iteration centered at one gives worst initial residual $(\kappa_D-1)/(\kappa_D+1)$. When $\kappa_D$ is large, moving the entire interval into $(0,2)$ does not make a fixed small iteration budget accurate.

\subsection{Finite Goldschmidt Iterations}
For a normalized denominator $z_{\rm G}$, NEXUS initializes $a_0=1-z_{\rm G}$ and $b_0=2-z_{\rm G}$, and then repeats $a_{t+1}=a_t^2$ and $b_{t+1}=b_t(1+a_{t+1})$. After $t$ iterations,
\begin{equation}
 1-z_{\rm G} b_t=(1-z_{\rm G})^{2^{t+1}}.
 \label{eq:goldres}
\end{equation}
The formula follows by induction from $z_{\rm G}(2-z_{\rm G})=1-(1-z_{\rm G})^2$. Convergence requires $|1-z_{\rm G}|<1$, but this alone does not imply useful accuracy after a few iterations. For illustration, $z_{\rm G}=10^{-8}$ and $t=4$ leave a relative residual greater than $0.999$.

For target $\varepsilon_{\rm G}$, require ${2^{t+1}\ge\log\varepsilon_{\rm G}/\log|1-z_{\rm G}|}$. A small $z_{\rm G}$ can therefore require substantially more work than the fixed iteration budget of a transferred configuration. The relative error of a small denominator is also sensitive to any absolute bootstrap perturbation.

\subsection{Exponential Shape Error and Stabilization Bias}
NEXUS and MOAI use the repeated-squaring approximation $E_{k_E}(z)=(1+z/2^{k_E})^{2^{k_E}}$. When $|z|/2^{k_E}<1$,
\begin{equation}
 \log E_{k_E}(z)=z-\frac{z^2}{2^{k_E+1}}
       +O\!\left(\frac{|z|^3}{2^{2k_E}}\right).
\end{equation}
The bias depends on $z$, so normalization cannot generally cancel it between different keys. Outside the approximation interval, extrapolation further increases the shape error. Small positive denominators also amplify relative inverse and arithmetic errors even when they remain representable.

MOAI additionally uses a denominator stabilizer $\varepsilon_{\rm stab}>0$. Even with a perfect inverse, normalizing by $D+\varepsilon_{\rm stab}$ gives $\sum_i\widehat p_i=D/(D+\varepsilon_{\rm stab})$. If $D\ll\varepsilon_{\rm stab}$, this changes the target appreciably. Rotation-free packing does not remove this numerical bias. Euston's better exponential polynomial addresses a different component and does not alone guarantee that its subsequent inverse converges sufficiently quickly.

\subsection{Implications for Homomorphic Softmax}
NEXUS and Euston fail the acceptance criteria (Section~\ref{sec:setup}) in plaintext; under encryption, their maximum errors are $0.76$--$1.00$ on the three full-row sets and both diverge on masked Llama (Table~\ref{tab:failed}). MOAI and Tricycle also exceed the thresholds. Conditioning must therefore address both exponential shape accuracy and reciprocal convergence. COAST uses a row-dependent log-partition anchor; Tricycle's statistical shift is a separate, input-dependent strategy.

\begin{figure*}[t]
\centering
\includegraphics[width=\textwidth]{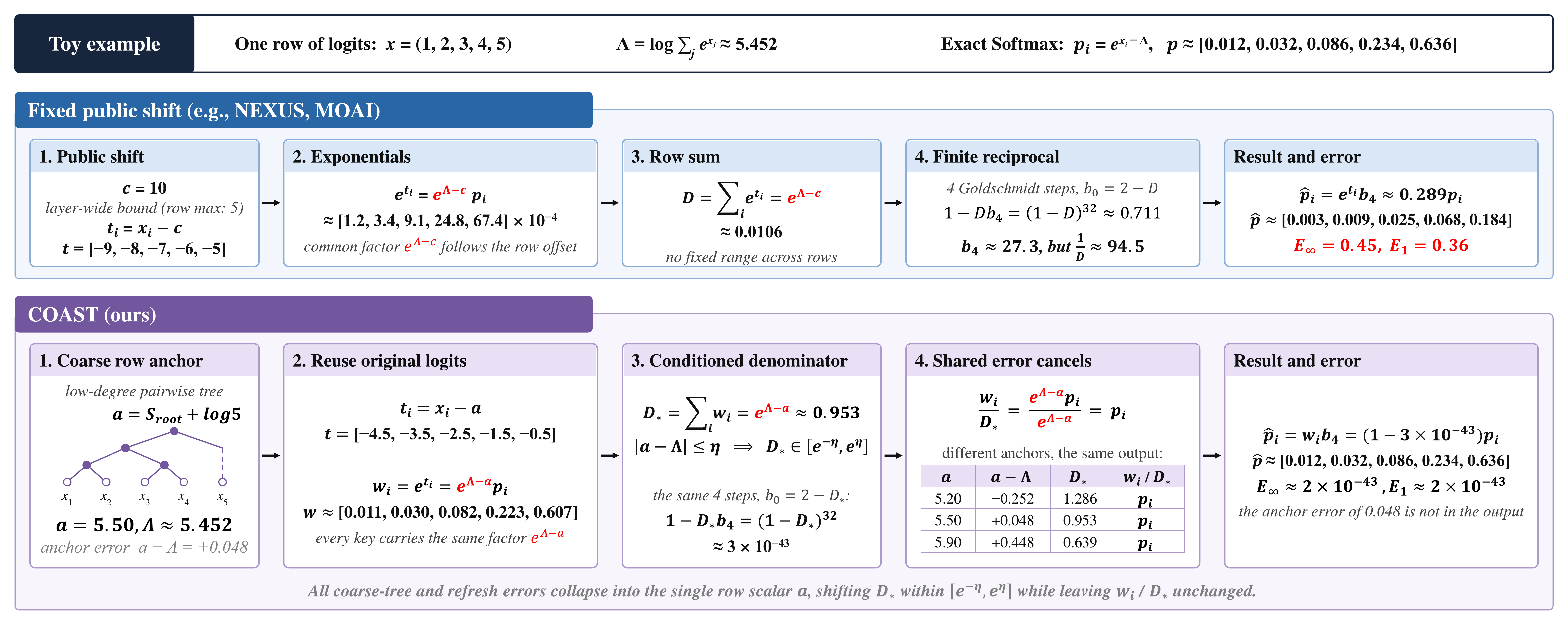}
\caption{Toy comparison of fixed-shift conditioning and COAST. Both paths use exact exponentials and four Goldschmidt updates to isolate the denominator effect. The shared anchor factor cancels under exact normalization; the displayed errors are reciprocal-only values in real arithmetic, not encrypted measurements. Section~\ref{sec:method} analyzes the implemented polynomial tail and CKKS errors.}
\label{fig:toy}
\end{figure*}

Figure~\ref{fig:toy} makes the conditioning requirement concrete for $x=(1,2,3,4,5)$. A fixed public shift $c=10$ yields a denominator of approximately $0.0106$, whereas a coarse anchor $a=5.50$ gives $D_*\approx0.953$. Under the same four-step reciprocal budget, the latter sharply reduces the normalization residual. Because the shared anchor factor cancels in $w_i/D_*$, the anchor $a$ need not be estimated to the final probability tolerance.

\section{COAST: A Coarse Anchor and a Precise Tail}
\label{sec:method}
\subsection{The Error-Cancelling Anchor}
\begin{proposition}[Anchor cancellation]
\label{prop:anchor}
For any finite row-wise scalar $a$, let $w_i=m_i e^{x_i-a}$ and $D_* =\sum_iw_i$. Then $w_i/D_*=p_i$. If $|a-\Lambda|\le\eta$, then $D_*\in[e^{-\eta},e^\eta]$.
\end{proposition}
\begin{proof}
$D_*=e^{-a}\sum_{i:m_i=1}e^{x_i}=e^{\Lambda-a}$. Dividing $w_i$ by $D_*$ removes the common factor $e^{-a}$.
\end{proof}
The anchor controls the reconstruction domain, not the final probability tolerance, allowing coarse anchor construction and high-precision reconstruction.

\subsection{A Count-Aware Polynomial Reduction Tree}
A node $A$ containing $n_A>0$ valid keys represents $S_A=\log\bigl((1/n_A)\sum_{i\in A}e^{x_i}\bigr)$. For two nonempty children, set $\alpha=n_A/(n_A+n_B)$, $c=\log(\alpha/(1-\alpha))$, and $\chi=\log\bigl(2[\alpha(1-\alpha)]^{1/2}\bigr)$. The weighted merge is exactly
\begin{align}
 F_\alpha(S_A,S_B)
 &=\log\bigl(\alpha e^{S_A}+(1-\alpha)e^{S_B}\bigr) \nonumber\\
 &=\frac{S_A+S_B}{2}
   +\log\cosh\frac{S_A-S_B+c}{2}+\chi.
 \label{eq:merge}
\end{align}
All counts and constants are public. We replace the log-cosh residual by an even polynomial $Q_R$ on $[-1,1]$, evaluated at $z=(S_A-S_B+c)/R$. A single nonempty child is copied. The root plus $\log\ell$ gives the anchor. An attention sink is a key position, often an initial token, that attracts substantial attention mass. When its position is fixed by the model or tokenization, the planner can place it inside the tree or join it by a final weighted merge; it remains part of the normalization support.

\paragraph{Length-consistent logical pairing}
At level $j$, the tree joins neighboring logical subtrees covering consecutive blocks of at most $2^{j-1}$ keys. Level 1 therefore joins adjacent keys for every valid prefix. For padded width $n=2^h$, placing key $k$ at physical leaf $\operatorname{bitrev}_h(k)$, which reverses its $h$ index bits, implements this logical order in the interleaved layout. Retained inputs and output probabilities preserve their logical key identities.

Unlike half-row-separated pairing, which can defer a short prefix's first merge to a level calibrated for larger subtrees, this topology keeps subtree sizes consistent with logical levels. The same level-specific calibration therefore applies across valid lengths; its spans define the fixed plan's approximation domain.

\Needspace{12\baselineskip}
\begin{lemma}[Pathwise anchor error]
\label{lem:tree}
Suppose each node is evaluated inside its specified polynomial domain. Let $\varepsilon_v$ bound its local approximation and public-copy error, and $\beta_v$ bound its local arithmetic or refresh perturbation in natural summary units. Then
\begin{equation}
 |\widehat a-\Lambda|
 \le \max_{\pi}\sum_{v\in\pi}(\varepsilon_v+\beta_v),
 \label{eq:treebound}
\end{equation}
where $\pi$ ranges over leaf-to-root paths; leaf representation errors are included if present. Any refresh of the completed anchor, after adding $\log\ell$, is included in $\beta_{\mathrm{root}}$.
\end{lemma}
\begin{proof}
The gradient of exact $F_\alpha$ has nonnegative entries summing to one. It is therefore 1-Lipschitz in $\ell_\infty$. At a parent, the child-error contribution is at most the larger child error, followed by at most $\varepsilon_v+\beta_v$ of local error. Induction gives the maximum path sum. Adding the public $\log\ell$ leaves the ideal error unchanged; rounding and an optional final-anchor refresh are included in $\beta_{\mathrm{root}}$.
\end{proof}
The bound holds even for nonmonotone polynomial merges; each parent interval includes propagated child-error budgets.

\subsection{Positive Carrier and One-Sided Reciprocal}
Let $W$ bound $\Lambda(x)-\min_{i:m_i=1}x_i$ from above. All valid shifted logits $t_i=x_i-a$ then lie in $I_t={[-W-\eta,\eta]}$. The calibrated plan estimates $\Lambda(x)-\min_{i:m_i=1}x_i$ with a margin; range-based planning uses the conservative bound $W=G+\log\ell$, where $G$ is the row spread.

Choose $P$ approximating $e^{t/2}$ on $I_t$, and form
\begin{equation}
 v_i=m_i P(t_i)^2,\qquad D=\sum_i v_i.
 \label{eq:carrier}
\end{equation}
The square ensures $v_i\ge0$ in real arithmetic. If $\tau$ bounds $|P(t)^2-e^t|$ on $I_t$, then $D\in[A,B]$, where $A=e^{-\eta}-\ell\tau$ and $B=e^\eta+\ell\tau$. For a shared plan, $n$ can replace $\ell$ conservatively. We require $A>0$.

For $0<A<B$, use the map $z(D)={(2D-A-B)}/{(B-A)}$ and set $z_0=z(0)$. For degree $d$, let $R_d(D)=T_{d+1}(z(D))/T_{d+1}(z_0)$, where $T_j$ is a Chebyshev polynomial of the first kind. A singleton interval uses its exact public reciprocal. Set
\begin{equation}
 r=\frac{1}{|T_{d+1}(z_0)|},\qquad
 b(D)=(1-r)\frac{1-R_d(D)}{D}.
 \label{eq:recip}
\end{equation}
Since $R_d(0)=1$, the numerator is divisible by $D$ and $b$ is a polynomial of degree at most $d$. Its coefficients are computed offline and evaluated homomorphically. Since $|R_d(D)|\le r$ on $[A,B]$,
\begin{equation}
 r^2\le 1-Db(D)\le2r-r^2<1.
 \label{eq:onesided}
\end{equation}
Finally, with $u_i=m_i/\ell$, COAST returns
\begin{equation}
 \widehat p_i=u_i+(v_i-u_iD)b(D).
 \label{eq:output}
\end{equation}
This is preferable to simply multiplying $v_i$ by an approximate inverse: its residual vector sums to zero regardless of the common inverse value.

\Needspace{11\baselineskip}
\subsection{End-to-End Approximation Guarantee}
\begin{theorem}[Polynomial reconstruction]
\label{thm:main}
Assume that all active tree and tail arguments are in their declared domains, $|a-\Lambda|\le\eta$, $\tau$ is a valid uniform carrier-error bound, and $\rho=\ell\tau e^\eta<1$. Let $b$ satisfy~\eqref{eq:onesided}, and evaluate~\eqref{eq:output} in real arithmetic. Then $\widehat p_i\ge0$, $\sum_i\widehat p_i=1$, and
\begin{equation}
 \norm{\widehat p-p}_\infty
 \le\TV(\widehat p,p)
 \le\frac{\rho}{1-\rho}+2r.
 \label{eq:mainbound}
\end{equation}
\end{theorem}
\begin{proof}
Let $w_i=m_i e^{x_i-a}$, $D_* =\sum_iw_i$, and $q_i=v_i/D$. We have $\norm{v-w}_1\le\ell\tau$, $|D-D_*|\le\ell\tau$, and $D\ge e^{-\eta}-\ell\tau$. Therefore,
\begin{align}
 \norm{q-p}_1
 &\le \frac{\norm{v-w}_1}{D}
    +\sum_iw_i\left|\frac1D-\frac1{D_*}\right| \nonumber\\
 &\le\frac{2\ell\tau}{D}\le\frac{2\rho}{1-\rho}.
\end{align}
Writing $\gamma=1-Db(D)$, \eqref{eq:output} becomes $\widehat p=(1-\gamma)q+\gamma u$. By~\eqref{eq:onesided}, $0\le\gamma\le2r-r^2<1$. Hence $\widehat p$ is a convex combination of probability distributions. The triangle inequality and $\TV(u,p)\le1$ give~\eqref{eq:mainbound}. For two probability vectors, the maximum component error is at most their total variation.
\end{proof}
The bound has no additive anchor-error term: $\eta$ enters through the carrier interval, denominator conditioning, and $\rho$. This separates intermediate precision from final accuracy. At a fixed aggregate error target, the carrier budget scales as $\tau=O(1/\ell)$.

\subsection{Common-Mode Versus Differential HE Error}
In the ideal identity, all errors committed inside the coarse tree can be absorbed into its final scalar anchor. In an actual packed circuit, however, broadcast and subsequent arithmetic can give key-dependent copies $a_i=a+\delta_i$. With exact exponentiation and normalization, the resulting distribution is $\softmax(x-\delta)$. If $\omega=\max_i\delta_i-\min_i\delta_i$, then
\begin{equation}
 \TV\bigl(\softmax(x-\delta),p\bigr)
 \le\tanh(\omega/4).
 \label{eq:differential}
\end{equation}
One proof bounds the Radon--Nikodym ratio by exponentially tilted weights whose maximum/minimum ratio is $e^\omega$; its extremum is a two-point distribution with value $(e^{\omega/2}-1)/(e^{\omega/2}+1)$.

Equation~\eqref{eq:differential} separates differential anchor perturbations from the common component removed by normalization. A total HE error budget combines this term with~\eqref{eq:mainbound} and bounds for input representation, coefficient rounding, and tail arithmetic. The analysis assumes valid approximation domains and successful bootstraps; the evaluation separately measures ciphertext-minus-plaintext execution error.

\begin{algorithm}[t]
\caption{COAST Softmax Evaluation}
\label{alg:coast}
\small
\KwIn{Encrypted logits $[x]$; public mask $m$; a frozen plan $\Pi$.}
\KwOut{Encrypted probabilities $[\widehat p]$.}
$\ell\gets\sum_i m_i$; $h\gets\lceil\log_2n\rceil$; retain $[x]$\;
Place key $k$ at physical leaf $\operatorname{bitrev}_h(k)$\;
Derive all subtree counts from $m$\;
\For{$j\gets1$ \KwTo $h$}{
  \ForEach{physical pair $(A,B)$ representing neighboring logical subtrees}{
    Read the public counts $n_A,n_B$\;
    \eIf{$n_A>0$ \textbf{and} $n_B>0$}{
      $[z]\gets([S_A]-[S_B]+c_v)/R_v$\;
      $[S_v]\gets([S_A]+[S_B])/2+Q_v([z])+\chi_v$\;
    }{
      \eIf{$n_A+n_B>0$}{
        $[S_v]\gets\operatorname{Copy}_{\Pi}([S_C])$, where $C\in\{A,B\}$ has $n_C>0$\;
      }{
        $[S_v]\gets0$\;
      }
    }
  }
  \If{$j$ is a refresh cut in $\Pi$}{
    $[S^{(j)}]\gets\operatorname{Refresh}_{\Pi}([S^{(j)}])$\;
  }
}
$[a]\gets[S_{\mathrm{root}}]+\log\ell$\;
\If{$\Pi$ schedules an anchor refresh}{
  $[a]\gets\operatorname{Refresh}_{\Pi}([a])$\;
}
Broadcast $[a]$ to the key slots of its row\;
\ForEach{key $i$ in SIMD}{
  $[t_i]\gets[x_i]-[a]$\;
  $[v_i]\gets m_i[P([t_i])]^2$\;
}
$[D]\gets\operatorname{RowSum}([v])$\;
$[\beta]\gets b([D])$; $u_i\gets m_i/\ell$\;
\Return $[\widehat p_i]=u_i+([v_i]-u_i[D])[\beta]$\;
\end{algorithm}

In Algorithm~\ref{alg:coast}, brackets denote ciphertexts and branches depend only on public counts or the frozen plan $\Pi$. The plan fixes $(R_v,Q_v,c_v,\chi_v)$ and state units. $\operatorname{Copy}_{\Pi}$ accounts for public contraction and its residual; $\operatorname{Refresh}_{\Pi}$ centers, normalizes, bootstraps, and restores the state. Offline checks ensure domain and level feasibility, with public masks controlling inactive slots. In all evaluated plans, refreshes precede the reconstruction tail.

\section{Depth-Aware Construction and Homomorphic Evaluation}
\label{sec:implementation}
\subsection{Kernel Ladder and Three-Layer Degree-Eight Form}
The anchor-kernel library in our implementation contains 107 even kernels with spans between 4 and 128. Degrees 6, 14, 30, and 62 use 3, 4, 5, and 6 evaluation levels in the chosen recursive series implementation. They are fitted by a discrete minimax linear program with $Q_R(0)=0$, using 4001 fitting points and 20001 validation points. The stored errors are FP64 validation estimates; the uniform bounds in Theorem~\ref{thm:main} specify the corresponding analytical requirements.

A useful exception to the series ladder is the degree-eight polynomial $Q(z)=m_4z^8+m_3z^6+m_2z^4+m_1z^2+m_0$. Choose a public state unit $s_{\rm unit}>0$ and an argument unit $\zeta=\lambda z$ so that the leading coefficient of the normalized polynomial is $\sigma\in\{-1,1\}$. For $w=\zeta^2$, coefficient matching yields
\begin{equation}
 \frac{Q(z)}{s_{\rm unit}}
 =\sigma\bigl((w^2+Aw+f)^2+Bw+r_0\bigr).
 \label{eq:sq8}
\end{equation}
If the coefficients of $w^3,w^2,w,w^0$ after removing the leading sign $\sigma$ are $c_3,c_2,c_1,c_0$, take $A=c_3/2$, $f=(c_2-A^2)/2$, $B=c_1-2Af$, and $r_0=c_0-f^2$. The three nested squares reach degree eight in three ciphertext--ciphertext layers. Public linear terms are evaluated in parallel with the appropriate squares; state-unit selection avoids an additional leading-coefficient level. The schedule accounts for the accompanying plaintext products separately. In the library, it reduces error to approximately $0.50$--$0.64$ of the degree-six kernel's error at the same level budget.

\subsection{Masks, Copies, and Invalid-Slot Control}
Series kernels fold public masks into leaf coefficients while bounding unused arguments to prevent amplification of masked-slot noise. Packed merge and copy slots share a monic degree-eight graph, so copy slots cannot zero the leading coefficient. Instead, the implementation contracts a single-child state to $|\zeta|\le H_c$ and evaluates the monic near-zero residual
\begin{align}
 &(\zeta^4-H_c^2\zeta^2+H_c^4/8)^2-H_c^8/128 \nonumber\\
 &\hspace{2em}=\frac{H_c^8}{128}T_8(\zeta/H_c),\qquad |\zeta|\le H_c.
 \label{eq:copy}
\end{align}
The copy error in natural units enters $\varepsilon_v$ in Lemma~\ref{lem:tree}. A computed pair can become a sole child at a later level. Any required contraction $s<1$ is propagated backward through the degree-eight kernel by including $s^{1/8}$ in its argument unit and adjusting public coefficients consistently, without an extra level or bootstrap. Public counts identify empty subtrees; weighted merges and sink placement are fixed in the plan.

\subsection{Packing and Refresh Placement}
The interleaved layout stores 2048 rows of 128 keys in eight 32768-slot ciphertexts. Bit-reversed placement implements neighboring-key reduction through whole-ciphertext pairs followed by within-ciphertext rotations, using 12 external rotations. States are stored in the next kernel's input units so public affine scaling folds into the polynomial coefficients. Input pre-scaling may be fused into the preceding $QK^T$ multiplication; the experiments exclude that upstream operator and universal layout conversion (Section~\ref{sec:evaluation}).

Only the shrinking tree states and, optionally, the final anchor are refreshed. Original ciphertexts are retained for reconstruction to avoid differential errors from transformed leaves. Subtracting calibration centers before refresh and restoring them afterward removes the estimated constant component; the refresh bound covers the remaining variation.

\subsection{Plan Search and Domain Contracts}
Starting with the cheapest ladder, the search raises the degree at the level with the largest estimated error, evaluating each escalation prefix with alternative sink placement and input masking. For each candidate, it derives $\eta$ along with the tail intervals and degrees, simulates available levels, and ranks feasible plans lexicographically by bootstrap count for the request, remaining output level, and anchor-error budget. The best feasible candidate is selected.

Two modes are implemented. \emph{Level-span mode}, used in our experiments, sizes each level from observed pair arguments with a margin. It defines an empirical approximation domain. \emph{Range mode} derives conservative spans from public logit bounds, row spread, count ratios, and propagated approximation errors. A declared box must cover weighted differences, including $\log(n_A/n_B)$, and must account for the locations of the first nonempty pairs in short masked rows.

The implemented planner adds an empirical execution allowance of 0.1 to the path sum of tabulated kernel errors, validates carrier error on a dense grid, and stores floating-point reciprocal coefficients from~\eqref{eq:recip}. These numerical estimates drive plan selection. Lemma~\ref{lem:tree} and Theorem~\ref{thm:main} provide the error guarantee when the corresponding uniform bounds hold.

\section{Complexity and Circuit Cost}
\label{sec:complexity}
\begin{table*}[t]
\caption{Selected COAST plans and errors. Panel (a) lists spans and degrees from leaves to root; degree-eight kernels use the square form. ``3 + anchor'' denotes refreshes after level 3 and at the final anchor. Parameters are rounded for display. Panel (b) gives worst encrypted and half-$L_1$ errors over three trials.}
\label{tab:plans}
\centering\small
\setlength{\tabcolsep}{3pt}\renewcommand{\arraystretch}{1.12}
\textbf{(a) Frozen plan parameters}\par\vspace{3pt}
\begin{tabular*}{\textwidth}{@{\extracolsep{\fill}}lllr rcl@{}}
\toprule
Row set & $(R_1,\ldots,R_7)$ & $(q_1,\ldots,q_7)$ & $\eta$ & $W$ & $d_E/d_I$ & Refreshes \\
\midrule
Qwen L63 & $(22,22,22,22,20,18,18)$ & $(14,8,8,8,8,8,8)$ & 1.401 & 29.39 & 31/31 & 6 \\
Gemma L59 & $(22,22,20,18,18,16,16)$ & $(14,8,8,8,8,8,8)$ & 1.152 & 27.87 & 31/31 & 6 \\
Llama L31 & $(64,28,24,22,22,22,20)$ & $(62,30,30,30,30,30,14)$ & 0.187 & 74.83 & 31/7 & 3 + anchor \\
Llama masked & $(72,28,20,20,20,20,20)$ & $(62,30,30,30,30,30,14)$ & 0.189 & 75.45 & 31/7 & 3 + anchor \\
\bottomrule
\end{tabular*}
\par\vspace{7pt}
\textbf{(b) Numerical accuracy and output state}\par\vspace{3pt}
\begin{tabular*}{\textwidth}{@{\extracolsep{\fill}}lrrrrrr@{}}
\toprule
Row set & $B_{\rm BTS}$ & $L_{\rm out}$ & Plain arithmetic & Noise model & Encrypted & Half-$L_1$ \\
\midrule
Qwen L63 & 1 & 2 & $4.0\e{-7}$ & $4.0\e{-7}$ & $4.1\e{-7}$ & $4.1\e{-7}$ \\
Gemma L59 & 1 & 2 & $3.2\e{-9}$ & $1.3\e{-8}$ & $1.7\e{-8}$ & $4.9\e{-8}$ \\
Llama L31 & 2 & 7 & $2.3\e{-8}$ & $2.9\e{-8}$ & $7.5\e{-8}$ & $8.8\e{-8}$ \\
Llama masked & 2 & 7 & $2.4\e{-8}$ & $3.6\e{-8}$ & $6.5\e{-8}$ & $8.1\e{-8}$ \\
\bottomrule
\end{tabular*}
\end{table*}

\subsection{Time Complexity and Multiplicative Depth}
We use a unit-cost model for additions and multiplications with fixed polynomial degrees and cryptographic parameters. Let $h=\lceil\log_2 n\rceil$; $\mu(d)$ and $\delta(d)$ are the chosen degree-$d$ evaluator's multiplication count and algebraic depth. Both depend on the schedule: Paterson--Stockmeyer evaluation reduces nonscalar products~\cite{ps}, but need not minimize depth. Public affine operations, reductions, and packed-state refresh costs are counted separately.

For a complete binary tree, level $j$ contains $n/2^j$ nodes. Write $q_j$ for its kernel degree, $d_E$ for the degree of $P$, and $d_I$ for the reciprocal degree. For one row, COAST uses
\begin{align}
 M^{\rm row}_{\CC}
 &=\sum_{j=1}^{h}\frac{n}{2^j}\mu(q_j)
   +n\bigl(\mu(d_E)+2\bigr)+\mu(d_I),
 \label{eq:rowcost}\\
 D^{\rm row}_{\CC}
 &\le\sum_{j=1}^{h}\delta(q_j)+\delta(d_E)+1
       +\delta(d_I)+1.
 \label{eq:rowdepth}
\end{align}
The two wide products per key are the square $P^2$ and the final residual multiplication. The sum in~\eqref{eq:rowdepth} follows the anchor-dependent critical path without refreshes. Public normalization, masking, scale alignment, and relinearization must be added for a concrete CKKS schedule. The retained-input branch bypasses the coarse tree.

For fixed degrees, COAST has $O(n)$ time complexity and $O(\log n)$ multiplicative depth. Maintaining a fixed error target as the row length grows can require higher tail degrees because Theorem~\ref{thm:main} scales the carrier budget as $\tau=O(1/\ell)$.

COAST and fixed-parameter normalize-and-square circuits both have linear time complexity, but differ in nonlinear-stage precision and placement. In our experiments, COAST's coarse shrinking tree and single precise tail require one or two bootstraps, versus five or seven for Cho Alg.~2. The cost model~\eqref{eq:time} relates these counts to latency.

\paragraph{Comparison with iterative methods}
For $k$ normalization rounds, an initial degree-$d_E$ exponential, and degree-$a_j$ inverse-square-root polynomials, Cho Alg.~2 requires
\begin{align}
 M_{\rm Cho2}&=n\mu(d_E)+3nk+\sum_{j=1}^{k}\mu(a_j),\nonumber\\
 D_{\rm Cho2}&=\delta(d_E)+\sum_{j=1}^{k}[\delta(a_j)+3].
\end{align}
NEXUS and MOAI instead combine repeated-squaring exponentials with a single inverse chain; Euston uses a scaled polynomial exponential. Cho Alg.~4 accumulates normalization factors, THOR and Cachemir alternate squaring and normalization, and THEMIS conditions stage denominators. Their costs depend on the polynomial degrees, iteration counts, and refresh plans. Table~\ref{tab:related} summarizes the design differences; Table~\ref{tab:ops} reports encrypted timing, bootstrap counts, and the measured operation counts.

\subsection{Packing, Time, and Bootstrapping}
For $b$ logical rows, let $C_x$ be the number of input ciphertexts, $C_j$ the actual number of tree-state ciphertexts evaluated at level $j$, and $C_D$ the number carrying row sums. With ideal compaction, $C_j$ is approximately $\lceil bn/(2^jS)\rceil$, but replication, reserved positions, and padding can increase it. A packed cost model is
\begingroup
\medmuskip=1mu
\thickmuskip=2mu
\begin{IEEEeqnarray}{l}
 M^{\rm pack}_{\CC}
 =\textstyle\sum_j C_j\mu(q_j)+C_x[\mu(d_E)+2]+C_D\mu(d_I),\IEEEeqnarraynumspace
 \label{eq:packed}
\end{IEEEeqnarray}
\endgroup
with layout-conversion and public-product costs recorded separately. If $\mathcal R$ is the set of refresh cuts, then
\begin{equation}
 B_{{\rm BTS},\rm COAST}=\sum_{j\in\mathcal R}C_j^{\rm refresh}
                  +C_{\rm anchor}^{\rm refresh}.
 \label{eq:bootcount}
\end{equation}
The refresh schedule depends jointly on the available levels, numerical domain, and packed state size. Equation~\eqref{eq:bootcount} captures its dependence on row length and request size.

For any method, a more informative time model than a multiplication count alone is
\begin{align}
 T \approx&\sum_{k}\bigl(M_{\CC,k}t_{\CC,k}
       +M_{\CP,k}t_{\CP,k}+M_{\Rot,k}t_{\Rot,k}\bigr)\nonumber\\
       &+\sum_{q=1}^{B_{\rm BTS}}t_{{\rm BTS},q}+T_{\rm add,pack,schedule}.
 \label{eq:time}
\end{align}
Here $k$ indexes the modulus level. Costs depend on the modulus level, rotation and key-switching implementations, and concurrency. A column layout can make a row sum rotation-free while evaluating many more ciphertexts for an underfilled request. Conversely, a row-packed kernel may be inexpensive per group but require many groups. Bootstrap invocations in Table~\ref{tab:ops} are counted separately from their internal operations, and their measured costs enter~\eqref{eq:time} explicitly.

\subsection{Execution Footprints}
Table~\ref{tab:plans} gives the four selected plans, all using neighboring-key reduction with the sink inside the tree. Qwen and Gemma combine six degree-eight kernels with one degree-14 kernel, permitting coarse anchors and a degree-31 reciprocal. Llama uses degrees 62, 30, and 14 to tighten the anchor budget below 0.19 and reduce the reciprocal to degree seven. The tails consume 15 and 13 CKKS levels, respectively; only tree states and, when needed, the final anchor are refreshed.

\section{Experimental Evaluation}
\label{sec:evaluation}
\begin{table}[t]
\caption{Encrypted data sets. All rows have 128 positions.}
\label{tab:data}
\centering\small\setlength{\tabcolsep}{2.2pt}\renewcommand{\arraystretch}{1.12}
\begin{tabular*}{\columnwidth}{@{\extracolsep{\fill}}lrrrc@{}}
\toprule
Set & Calib. & Test & \shortstack{Valid\\keys} & \shortstack{Logit\\extrema} \\
\midrule
Qwen L63 &1296&1392&128& $[-2.9,21.8]$\\
Gemma L59&1792&1856&128& $[-9.6,14.3]$\\
Llama L31&1568&1632&128& $[-17.1,62.2]$\\
Llama masked&2105&1991&65--127& $[-15.3,66.9]$\\
\bottomrule
\end{tabular*}
\end{table}
\begin{table*}[t]
\caption{Encrypted evaluation: mean time and worst error over three trials. $M_\CC$ includes squaring; $M_\CP$ counts rescaled plaintext products; bootstrap-internal operations are excluded. $\dagger$: 256-row partial request.}
\label{tab:ops}
\centering\small\setlength{\tabcolsep}{5pt}
\begin{tabular}{llrrrrrrr}
\toprule
Row set & Method & $M_\CC$ & $M_\CP$ & $M_\Rot$ & $B_{\rm BTS}$ & $L_{\rm out}$ & Time (s) & Worst $E_\infty$ \\
\midrule
\rowcolor{coastrowgray}
Qwen L63 & \textbf{COAST} & 168 & 350 & 12 & 1 & 2 & 80.3 & $4.1\e{-7}$\\
 & THOR & 138 & 65 & 8 & 1 & 5 & 80.0 & $2.7\e{-4}$\\
 & Cho Alg.~2 & 271 & 279 & 40 & 5 & 6 & 379.2 & $6.5\e{-4}$\\
 & THEMIS & 1562 & 1170 & 0 & 1 & 0 & 115.9 & $7.5\e{-4}$\\
 & Cachemir$^\dagger$ & 58 & 10 & 21 & 1 & 0 & 81.2 & $4.3\e{-4}$\\
\midrule
\rowcolor{coastrowgray}
Gemma L59 & \textbf{COAST} & 168 & 350 & 12 & 1 & 2 & 79.0 & $1.7\e{-8}$\\
 & THOR & 138 & 65 & 8 & 1 & 5 & 79.5 & $4.4\e{-4}$\\
 & Cho Alg.~2 & 271 & 279 & 40 & 5 & 6 & 379.3 & $1.2\e{-3}$\\
 & THEMIS & 1702 & 1307 & 0 & 129 & 8 & 2646.0 & $1.8\e{-3}$\\
 & Cachemir$^\dagger$ & 56 & 10 & 21 & 1 & 1 & 82.2 & $6.8\e{-4}$\\
\midrule
\rowcolor{coastrowgray}
Llama L31 & \textbf{COAST} & 261 & 425 & 12 & 2 & 7 & 160.8 & $7.5\e{-8}$\\
 & THOR & 194 & 67 & 16 & 3 & 0 & 231.1 & $6.6\e{-4}$\\
 & Cho Alg.~2 & 339 & 301 & 56 & 7 & 2 & 538.9 & $1.5\e{-3}$\\
 & THEMIS & 1818 & 1682 & 0 & 129 & 9 & 2653.3 & $2.0\e{-3}$\\
 & Cachemir$^\dagger$ & 121 & 18 & 63 & 6 & 1 & 469.3 & $1.8\e{-3}$\\
\midrule
\rowcolor{coastrowgray}
Llama masked & \textbf{COAST} & 261 & 425 & 12 & 2 & 7 & 159.4 & $6.5\e{-8}$\\
 & THOR & 217 & 81 & 21 & 5 & 5 & 376.2 & $2.0\e{-3}$\\
 & Cho Alg.~2 & 339 & 309 & 56 & 7 & 1 & 528.9 & $9.0\e{-4}$\\
 & THEMIS & 1819 & 1807 & 0 & 129 & 9 & 2632.1 & $2.1\e{-3}$\\
 & Cachemir$^\dagger$ & 123 & 19 & 63 & 6 & 1 & 452.4 & $2.2\e{-3}$\\
\bottomrule
\end{tabular}
\end{table*}

\subsection{Setup and Metrics}
\label{sec:setup}
We implement COAST and nine baselines using SEAL 4.1 and NEXUS real-valued bootstrapping.\footnote{\url{https://github.com/zju-abclab/NEXUS}} Experiments use Intel Xeon Gold 6530 processors, approximately 1\,TB of memory, eight pinned threads, and four bootstrapper instances. All methods share $N=2^{16}$, 32768 slots, scale $2^{42}$, input level $L_{\rm in}=20$, and a 1603-bit total modulus. A sparse ternary secret of weight 192 and error standard deviation 3.2 yield an estimated 130.4-bit security level~\cite{estimator}.

Table~\ref{tab:data} covers narrow- and wide-range final-layer rows and a masked variant, with prompt-disjoint calibration and test sets. We compare floating-point, simulated, and encrypted outputs with high-precision softmax. Latency excludes key generation and is averaged over three independent trials; errors are worst-case across trials. The simulator tracks levels, scales, arithmetic noise, bootstrap gain, and variance- and mean-dependent bootstrap distortion to select configurations.

A configuration is eligible only if calibration succeeds and every evaluated row is finite with $E_\infty\le10^{-2}$ and $E_1\le0.05$. Precision tiers require $E_\infty\le\varepsilon_{\rm tier}$ and $E_1\le5\varepsilon_{\rm tier}$ for $\varepsilon_{\rm tier}\in\{10^{-2},10^{-3},3\e{-4}\}$.

Encrypted tests include all operator refreshes; whole-model plaintext tests isolate approximation effects using calibration text separate from benchmark prompts.

\subsection{Baselines and Comparison Protocol}
The nine baselines follow the designs in Table~\ref{tab:related}. NEXUS and MOAI use $k_E=7$ with four and sixteen inverse iterations, respectively; Euston uses a degree-seven exponential. Cachemir uses standard Goldschmidt without its system-level refresh-placement search. THEMIS retains its final-denominator refresh when feasible; additional main-thread refreshes yield the 129-bootstrap configurations.

Polynomial parameters use calibration rows. A refresh-normalization target specifies the public magnitude used to scale a ciphertext before bootstrapping. Baseline targets additionally use noise-model tuning on test rows; COAST fixes the target at one. Precision tiers filter these fixed configurations without retuning. COAST, THOR, and Cho use 2048-row groups; THEMIS uses 128 column-packed ciphertexts with 32768-row capacity and 4.25--6.08\% occupancy. We measure request latency, not full-capacity throughput. Cachemir's 256-row microbenchmark is excluded from full-request comparisons.

\subsection{Encrypted Accuracy and Efficiency}
Table~\ref{tab:ops} reports measured costs and errors. COAST matches THOR's narrow-domain latency and is $1.44\times$ and $2.36\times$ faster on full and masked Llama; speedups over Cho Alg.~2 are $3.32$--$4.80\times$. Relative to Cho Alg.~2, COAST's additional plaintext products are offset by fewer ciphertext products and, most importantly, fewer refreshes.

\paragraph{Cost attribution}
On Qwen and Gemma, COAST uses 168 ciphertext products versus Cho Alg.~2's 271 and one refresh versus five; on Llama, the corresponding counts are 261 versus 339 and two versus seven. THOR uses fewer ciphertext products, yet additional refreshes make its wider requests slower. Thus, latency follows the full cost model in~\eqref{eq:time}, not multiplication count alone.

On masked Llama (65--127 valid keys), COAST uses the same operation counts as on full Llama, with runtimes of 159.4 and 160.8~s, respectively. Count-aware merges and copies handle variable support without extra refreshes or normalization.

\begin{figure*}[t]
\centering
\includegraphics[width=0.86\textwidth]{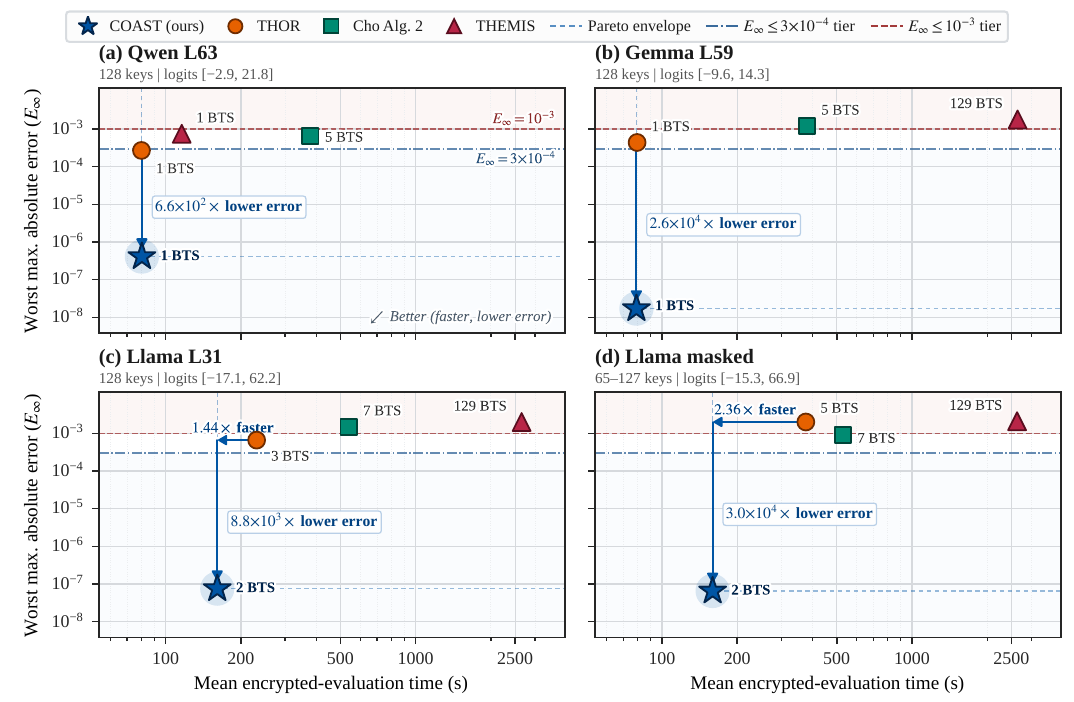}
\caption{Mean encrypted latency versus worst maximum absolute error for the eligible full-request configurations in Table~\ref{tab:ops}; lower and left are preferable. BTS labels give bootstrap counts, and horizontal lines mark $E_\infty=10^{-3}$ and $3\e{-4}$. The dotted step envelope identifies nondominated plotted points; blue arrows compare COAST with THOR using ratios from unrounded records. Cachemir's 256-row microbenchmark is excluded.}
\label{fig:tradeoff}
\end{figure*}

COAST achieves $E_\infty=1.7\e{-8}$--$4.1\e{-7}$. The largest error reductions relative to THOR and Cho Alg.~2 are $3.0\e{4}$ and $7.3\e{4}$, computed from unrounded worst-over-trial errors; speedups use unrounded mean times. Figure~\ref{fig:tradeoff} shows the accuracy--latency trade-off. At the $3\e{-4}$ tier, only COAST passes on Gemma and both Llama sets; THOR also passes on Qwen. At $10^{-3}$ on masked Llama, both COAST and Cho Alg.~2 pass, with $3.32\times$ lower latency for COAST.

\begin{table}[t]
\caption{Configurations ineligible in every run. Entries are worst encrypted $E_\infty$; ``div.'' denotes numerical divergence. All except Cho Alg.~4 already fail in plaintext.}
\label{tab:failed}
\centering\small
\begin{tabular}{@{}lrrrr@{}}
\toprule
Method & Qwen & Gemma & Llama & Masked\\
\midrule
NEXUS &0.95&0.97&1.00&div.\\
MOAI &div.&div.&div.&div.\\
Euston &0.76&0.87&1.00&div.\\
Tricycle &0.025&div.&0.020&0.012\\
Cho Alg.~4 &0.029&0.032&0.071&0.078\\
\midrule
\multicolumn{5}{@{}l@{}}{Bootstrap counts in the same order of sets:}\\
NEXUS &0&0&0&0\\
MOAI &1&1&1&1\\
Euston &0&0&0&0\\
Tricycle &0&0&0&0\\
Cho Alg.~4 &6&6&9&9\\
\bottomrule
\end{tabular}
\end{table}

Table~\ref{tab:failed} lists ineligible configurations. Unlike NEXUS, MOAI, Euston, and Tricycle, Cho Alg.~4 fails only under encryption: its error grows from at most $6\e{-11}$ to $0.029$--$0.078$. When a shared normalization factor with relative perturbation $\varepsilon_{\rm rel}$ is raised to the $2^k$ power, its first-order relative error is amplified to $2^k\varepsilon_{\rm rel}$, providing a mechanism for this loss of accuracy.

Both Cho variants preserve task scores (Table~\ref{tab:llm}) but propagate execution errors differently. COAST confines coarse-tree perturbations to the anchor and reconstructs from retained inputs.

\begin{table*}[!t]
\caption{Zero-shot plaintext scores (\%). ARC and HellaSwag use normalized accuracy; MMLU, QNLI, and BoolQ use accuracy. MMLU contains 2280 questions; the other evaluation sets are complete.}
\label{tab:llm}
\centering\small\setlength{\tabcolsep}{0.95pt}\renewcommand{\arraystretch}{1.10}
\begin{tabular}{@{}l*{15}{c}@{}}
\toprule
& \multicolumn{5}{c}{Llama-3.1-8B} & \multicolumn{5}{c}{Qwen3.8-27B} & \multicolumn{5}{c}{Gemma-4-31B}\\
\cmidrule(lr){2-6}\cmidrule(lr){7-11}\cmidrule(l){12-16}
Method & MMLU & ARC & HellaSwag & QNLI & BoolQ & MMLU & ARC & HellaSwag & QNLI & BoolQ & MMLU & ARC & HellaSwag & QNLI & BoolQ\\
\midrule
Native & 65.18 & 55.12 & 79.32 & 49.70 & 83.15 & 83.99 & 58.62 & 82.84 & 83.53 & 86.64 & 81.89 & 57.51 & 63.33 & 84.83 & 89.14\\
Exact & 65.18 & 54.86 & 79.26 & 49.70 & 82.97 & 84.04 & 58.70 & 82.82 & 83.56 & 86.85 & 81.75 & 57.76 & 63.36 & 84.50 & 89.20\\
\rowcolor{coastrowgray}
\textbf{COAST} & \textbf{64.74} & \textbf{54.86} & \textbf{79.34} & \textbf{49.75} & \textbf{82.94} & \textbf{83.86} & \textbf{58.70} & \textbf{82.85} & \textbf{83.42} & \textbf{86.70} & \textbf{81.89} & \textbf{57.76} & \textbf{63.52} & \textbf{84.72} & \textbf{89.30}\\
Cho Alg.~2 & 65.00 & 54.95 & 79.28 & 49.72 & 83.03 & 84.04 & 58.70 & 82.85 & 83.47 & 86.73 & 81.80 & 57.59 & 63.42 & 84.72 & 89.27\\
Cho Alg.~4 & 65.44 & 55.03 & 79.34 & 49.68 & 82.87 & 83.90 & 58.70 & 82.90 & 83.60 & 86.61 & 81.93 & 57.94 & 63.30 & 84.70 & 89.24\\
THOR & 64.96 & 53.07 & 77.72 & 50.49 & 82.42 & 83.95 & 58.87 & 82.89 & 83.49 & 86.94 & 81.89 & 57.76 & 63.26 & 84.64 & 89.14\\
Cachemir & 64.96 & 53.24 & 77.93 & 50.54 & 82.54 & 83.90 & 58.62 & 82.81 & 83.38 & 86.76 & 81.62 & 57.51 & 63.24 & 84.77 & 89.11\\
THEMIS & 64.87 & 52.73 & 77.09 & 50.10 & 80.37 & 83.99 & 58.79 & 82.87 & 83.51 & 86.76 & 81.89 & 57.85 & 63.57 & 84.79 & 88.93\\
NEXUS & 25.09 & 26.62 & 29.00 & 51.40 & 40.55 & 37.63 & 48.63 & 69.04 & 49.41 & 66.36 & 25.48 & 25.60 & 26.25 & 50.01 & 47.13\\
MOAI & 33.99 & 46.33 & 75.64 & 51.47 & 72.94 & 82.59 & 60.75 & 83.47 & 61.50 & 88.20 & 24.39 & 23.81 & 29.63 & 49.68 & 50.80\\
Euston & 27.28 & 44.62 & 72.37 & 50.56 & 49.30 & 72.81 & 58.87 & 81.38 & 56.80 & 76.76 & 23.55 & 25.17 & 26.21 & 48.49 & 43.70\\
Tricycle & 41.45 & 40.44 & 69.24 & 48.80 & 65.08 & 78.33 & 57.68 & 81.25 & 71.00 & 81.35 & 28.16 & 27.30 & 39.60 & 53.01 & 54.86\\
\bottomrule
\end{tabular}
\end{table*}

\paragraph{Approximation and execution error}
Table~\ref{tab:plans} separates approximation and execution error. Qwen's $4.0\e{-7}$ plaintext error dominates its $1.5\e{-8}$ encrypted-versus-plaintext discrepancy. On full and masked Llama, worst encrypted errors are approximately 2.6 and 1.8 times the noise-model predictions, respectively, while remaining below $10^{-7}$. Gemma's worst error increases from $3.2\e{-9}$ in plaintext to at most $1.7\e{-8}$ under encryption, distinguishing execution error from the polynomial approximation floor.

Qwen and Gemma use anchor budgets of approximately 1.40 and 1.15 with a degree-31 reciprocal; Llama uses budgets below 0.19 with a degree-seven reciprocal. Consistent with Theorem~\ref{thm:main}, shared anchor error conditions the tail without an additive final-error term. Remaining error comes from the carrier, reciprocal, and differential execution perturbations.

\subsection{Zero-Shot Model Accuracy}
\label{sec:plaintext}
We replace all 32, 16, and 60 softmax-attention layers of Llama-3.1-8B, Qwen3.8-27B, and Gemma-4-31B. Qwen has 64 total blocks; its final softmax block is L63. Each layer uses 4096 calibration rows from 48 WikiText-103 training sequences of 4096 tokens~\cite{wikitext}. Zero-shot evaluation runs in \texttt{lm-evaluation-harness}~\cite{lmharness} on an H100 GPU with BF16 weights, FP32 attention scores, and no encryption noise, excluding padded queries. Native retains the model's built-in attention; Exact evaluates exact softmax through the same hook as the approximations. Their scores differ by at most 0.33 percentage points. Exact is the paired reference, isolating softmax on identical FP32 scores.

The five benchmarks are MMLU (2280 questions, 40 per subject)~\cite{mmlu}, \mbox{ARC-Challenge} (1172 test questions)~\cite{arc}, HellaSwag (10042 validation examples)~\cite{hellaswag}, QNLI (5463 validation examples), and BoolQ (3270 validation examples)~\cite{glue,boolq}. Table~\ref{tab:llm} specifies their metrics; prompts reach approximately 1260 tokens.

Across all 15 model--task pairs, COAST changes accuracy by $-0.44$ to $+0.22$ points (comparable to Cho Algorithms~2 and~4) and matches Exact on \mbox{ARC-Challenge} for every model. Changes are $-0.18$ to $+0.03$ points on Qwen and $+0.00$ to $+0.22$ points on Gemma, across multiple-choice and binary tasks. THOR and Cachemir lose approximately 1.3--1.8 points on Llama \mbox{ARC-Challenge} and HellaSwag; THEMIS loses 2.60 points on Llama BoolQ. NEXUS, MOAI, Euston, and Tricycle degrade more substantially.

\paragraph{Paired correctness}
\label{sec:paired}
Table~\ref{tab:paired} reports lost (correct-to-incorrect) and gained (incorrect-to-correct) answers relative to Exact. All 15 COAST sign tests yield $p\ge0.14$, detecting no net correctness change despite differences in individual predictions. Of 105 comparisons of Native, COAST, Cho Algorithms~2 and~4, THOR, Cachemir, and THEMIS against Exact, five survive Bonferroni correction: THOR, Cachemir, and THEMIS on Llama HellaSwag, THEMIS on Llama BoolQ, and Cachemir on Llama QNLI. The last occurs on a task with a near-chance Exact score of 49.70\%.

\begin{table}[t]
\caption{COAST versus exact softmax: paired correctness changes; $\Delta$ is the percentage-point change from unrounded counts; $p$ is the two-sided sign-test $p$-value. ARC and HellaSwag use normalized accuracy.}
\label{tab:paired}
\centering\small\setlength{\tabcolsep}{5pt}
\begin{tabular}{@{}llrrrr@{}}
\toprule
Model & Task & $\Delta$ & Lost & Gained & $p$ \\
\midrule
Llama & MMLU & -0.44 & 31 & 21 & 0.21\\
 & ARC & +0.00 & 5 & 5 & 1.00\\
 & HellaSwag & +0.08 & 31 & 39 & 0.40\\
 & QNLI & +0.05 & 14 & 17 & 0.72\\
 & BoolQ & -0.03 & 13 & 12 & 1.00\\
\midrule
Qwen & MMLU & -0.18 & 8 & 4 & 0.39\\
 & ARC & +0.00 & 5 & 5 & 1.00\\
 & HellaSwag & +0.03 & 15 & 18 & 0.73\\
 & QNLI & -0.15 & 25 & 17 & 0.28\\
 & BoolQ & -0.15 & 10 & 5 & 0.30\\
\midrule
Gemma & MMLU & +0.13 & 12 & 15 & 0.70\\
 & ARC & +0.00 & 10 & 10 & 1.00\\
 & HellaSwag & +0.16 & 102 & 118 & 0.31\\
 & QNLI & +0.22 & 22 & 34 & 0.14\\
 & BoolQ & +0.09 & 5 & 8 & 0.58\\
\bottomrule
\end{tabular}
\end{table}

\section{Security and Discussion}
\label{sec:reliability}
\subsection{Confidentiality and Bootstrap Reliability}
With public dimensions, masks, and a frozen plan $\Pi$, COAST's ciphertext circuit has no logit-dependent control flow. Calibration uses public WikiText-103 or prompt-disjoint benchmark rows, not private online requests. Confidentiality follows from CKKS and its evaluation-key assumptions. Only the secret-key holder observes decrypted outputs and any decryption or numerical failures; neither the outputs nor the corresponding status feedback is returned to the server. Exposing this information requires protection against approximate-decryption leakage~\cite{limicciancio}, such as separately parameterized noise flooding~\cite{noiseflooding}.

Bootstrap correctness also depends on the refresh range~\cite{bossuat}. COAST reduces refreshes and absorbs their shared error into the anchor, but still requires valid tree and tail domains. The measured backend uses the same sparse ternary key for encryption and bootstrapping, without a separate dense-to-sparse encapsulation stage.

\subsection{Domain Coverage and Scaling}
Observed domain-exceedance rates are 7.2--19.0 (Llama), 0.27--1.6 (Gemma), and at most 0.015 (Qwen) per million attention-row evaluations. These are per-row evaluation rates, not independent-query failure probabilities. Out-of-domain inputs can cause uncontrolled approximation error or bootstrap failure; COAST provides no input-dependent recovery.

Encrypted measurements cover four 128-key final-layer requests; plaintext tests cover all softmax layers on five tasks. For other lengths, fixed-degree time complexity remains linear, while tail precision and refresh counts follow Theorem~\ref{thm:main} and~\eqref{eq:bootcount}.

\Needspace{7\baselineskip}
\section{Conclusion}
COAST combines a low-degree tree for a coarse log-partition anchor with accurate probability reconstruction from retained logits. Anchor error cancellation relaxes intermediate precision requirements, while the positive polynomial carrier and compact-domain reciprocal support an output-error bound.

Across three models and five benchmarks, COAST changes accuracy by $-0.44$ to $+0.22$ percentage points. In the 128-key encrypted experiments, it achieves maximum absolute errors of $1.7\e{-8}$--$4.1\e{-7}$ with one or two bootstraps. Its latency matches THOR on Qwen L63 and Gemma L59 while reducing maximum absolute error by factors of approximately $6.6\e{2}$ and $2.6\e{4}$, respectively. On the two Llama sets, it achieves speedups of $1.44\times$ and $2.36\times$ over THOR; speedups over Cho Alg.~2 range from $3.32\times$ to $4.80\times$. These results demonstrate that error-aware precision separation can reduce concrete homomorphic cost while retaining linear time complexity.

The source code will be made publicly available upon acceptance.

\bibliographystyle{IEEEtranDOI}
\bibliography{references}
\end{document}